\documentclass[twoside,twocolumn,9pt]{article}
\usepackage{extsizes}
\usepackage[super,sort&compress,comma]{natbib}
\usepackage[version=3]{mhchem}
\usepackage[left=1.5cm, right=1.5cm, top=1.785cm, bottom=2.0cm]{geometry}
\usepackage{balance}
\usepackage{mathptmx}
\usepackage{sectsty}
\usepackage{graphicx}
\usepackage{lastpage}
\usepackage[format=plain,justification=justified,singlelinecheck=false,font={stretch=1.125,small,sf},labelfont=bf,labelsep=space]{caption}
\usepackage{float}
\usepackage{fancyhdr}
\usepackage{fnpos}
\usepackage[english]{babel}
\addto{\captionsenglish}{%
  
}
\usepackage{array}
\usepackage{droidsans}
\usepackage{charter}
\usepackage[T1]{fontenc}
\usepackage[usenames,dvipsnames]{xcolor}
\usepackage{setspace}
\usepackage[compact]{titlesec}
\usepackage{hyperref}

\usepackage{epstopdf}

\usepackage{amsmath}
\usepackage{amssymb}
\usepackage{bm}

\hypersetup{colorlinks=true,linkcolor=blue,citecolor=blue,urlcolor=blue}

\newcommand{\Ekin}{E_{\mathrm{kin}}}
\newcommand{\thdev}{\theta_{\mathrm{dev}}}
\newcommand{\Pexp}{P_{\mathrm{exp}}(R)}

\definecolor{cream}{RGB}{222,217,201}

\begin{document}

\pagestyle{fancy}
\thispagestyle{plain}
\fancypagestyle{plain}{
\renewcommand{\headrulewidth}{0pt}
}


\makeFNbottom
\makeatletter
\renewcommand\LARGE{\@setfontsize\LARGE{15pt}{17}}
\renewcommand\Large{\@setfontsize\Large{12pt}{14}}
\renewcommand\large{\@setfontsize\large{10pt}{12}}
\renewcommand\footnotesize{\@setfontsize\footnotesize{7pt}{10}}
\makeatother

\renewcommand{\thefootnote}{\fnsymbol{footnote}}
\renewcommand\footnoterule{\vspace*{1pt}%
\color{cream}\hrule width 3.5in height 0.4pt \color{black}\vspace*{5pt}}
\setcounter{secnumdepth}{5}

\makeatletter
\renewcommand\@biblabel[1]{#1}
\renewcommand\@makefntext[1]%
{\noindent\makebox[0pt][r]{\@thefnmark\,}#1}
\makeatother
\renewcommand{\figurename}{\small{Fig.}~}
\sectionfont{\sffamily\Large}
\subsectionfont{\normalsize}
\subsubsectionfont{\bf}
\setstretch{1.125} 
\setlength{\skip\footins}{0.8cm}
\setlength{\footnotesep}{0.25cm}
\setlength{\jot}{10pt}
\titlespacing*{\section}{0pt}{4pt}{4pt}
\titlespacing*{\subsection}{0pt}{15pt}{1pt}


\fancyfoot{}
\fancyfoot[LO,RE]{\vspace{-7.1pt}\includegraphics[height=9pt]{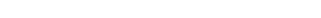}}
\fancyfoot[CO]{\vspace{-7.1pt}\hspace{11.9cm}\includegraphics{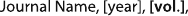}}
\fancyfoot[CE]{\vspace{-7.2pt}\hspace{-13.2cm}\includegraphics{head_foot/RF}}
\fancyfoot[RO]{\footnotesize{\sffamily{1--\pageref{LastPage} ~\textbar  \hspace{2pt}\thepage}}}
\fancyfoot[LE]{\footnotesize{\sffamily{\thepage~\textbar\hspace{4.65cm} 1--\pageref{LastPage}}}}
\fancyhead{}
\renewcommand{\headrulewidth}{0pt}
\renewcommand{\footrulewidth}{0pt}
\setlength{\arrayrulewidth}{1pt}
\setlength{\columnsep}{6.5mm}
\setlength\bibsep{1pt}


\makeatletter
\newlength{\figrulesep}
\setlength{\figrulesep}{0.5\textfloatsep}

\newcommand{\topfigrule}{\vspace*{-1pt}%
\noindent{\color{cream}\rule[-\figrulesep]{\columnwidth}{1.5pt}} }

\newcommand{\botfigrule}{\vspace*{-2pt}%
\noindent{\color{cream}\rule[\figrulesep]{\columnwidth}{1.5pt}} }

\newcommand{\dblfigrule}{\vspace*{-1pt}%
\noindent{\color{cream}\rule[-\figrulesep]{\textwidth}{1.5pt}} }

\makeatother



\twocolumn[
  \begin{@twocolumnfalse}
{\includegraphics[height=30pt]{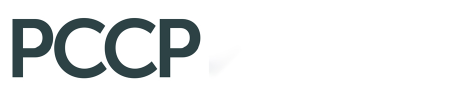}\hfill\raisebox{0pt}[0pt][0pt]{\includegraphics[height=55pt]{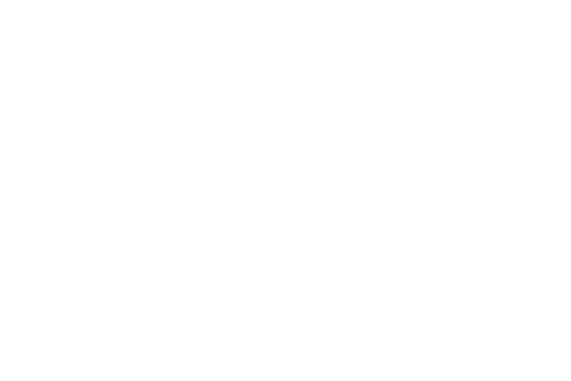}}\\[1ex]
\includegraphics[width=18.5cm]{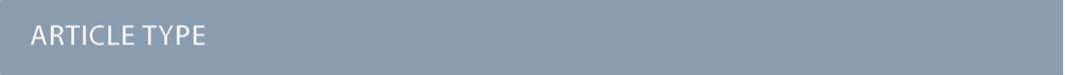}}\par
\vspace{1em}
\sffamily
\begin{tabular}{m{4.5cm} p{13.5cm} }

\includegraphics{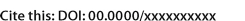} & \noindent\LARGE{\textbf{Locating NaMg dimers on helium nanodroplets using Coulomb explosion imaging}} \\
\vspace{0.3cm} & \vspace{0.3cm} \\

 & \noindent\large{Emil Hansen,\textit{$^{a}$} Julie Olsen,\textit{$^{a}$} Henrik H. Kristensen,\textit{$^{b}$} Jai Khatri,\textit{$^{c}$} Lorenz Kranabetter,\textit{$^{c}$} Markus Koch\textit{$^{d}$} and Henrik Stapelfeldt$^{\ast}$\textit{$^{c}$}} \\

\includegraphics{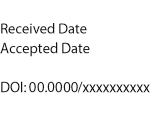} & \noindent\normalsize{We form NaMg molecules on helium nanodroplets by sequential pickup of Na and Mg atoms. Because Na is heliophobic whereas Mg is heliophilic, the key question is whether NaMg resides at the droplet surface or is embedded in the helium. We address this question using femtosecond laser-induced Coulomb-explosion imaging. A 50-fs laser pulse ionizes NaMg to NaMg\(^{2+}\) or NaMg\(^{3+}\), which fragment into Na\(^+\) + Mg\(^+\) and Na\(^+\) + Mg\(^{2+}\) ion pairs, respectively. Radial and angular covariance maps identify these channels and distinguish them from signals due to Na\(_2\) and Mg\(_n\) clusters also formed in the droplets. Three observations establish that NaMg resides at the droplet surface. First, the kinetic energies of coincidence-filtered NaMg fragments agree with those expected for Coulomb explosion of isolated NaMg. Second, the internuclear-distance distribution inferred from the Na\(^+\) + Mg\(^{2+}\) channel peaks at \(3.56~\text{\AA}\), consistent with the maximum of the calculated ground-state probability density, although the experimental distribution is approximately four times broader. Third, the NaMg fragments exhibit narrow angular correlations, with relative emission angles deviating from \(180^\circ\) by several degrees because the trajectories are bent due to attraction of the ions to the droplet. In contrast, Mg\(^+\) ions from Mg\(_n\) clusters have substantially lower kinetic energies than expected for the gas phase and show only weak angular correlations, indicating that Mg\(_n\) clusters are located in the droplet interior.} \\

\end{tabular}

 \end{@twocolumnfalse} \vspace{0.6cm}

  ]


\renewcommand*\rmdefault{bch}\normalfont\upshape
\rmfamily
\section*{}
\vspace{-1cm}


\footnotetext{\textit{$^{a}$~Department of Physics and Astronomy, Aarhus University, Ny Munkegade 120, DK-8000 Aarhus C, Denmark.}}
\footnotetext{\textit{$^{b}$~Niels Bohr Institute, University of Copenhagen, Blegdamsvej 17, DK-2100 Copenhagen, Denmark.}}
\footnotetext{\textit{$^{c}$~Department of Chemistry, Aarhus University, Langelandsgade 140, DK-8000 Aarhus C, Denmark. E-mail: henriks@chem.au.dk}}
\footnotetext{\textit{$^{d}$~Institute of Experimental Physics, Graz University of Technology, Graz, Austria.}}



\section{Introduction}

Helium nanodroplets provide a uniquely cold (0.37~K) and weakly interacting environment in which atoms, molecules, and molecular complexes that are difficult to prepare in the gas phase can be formed and studied.\cite{Toennies2004,Stienkemeier2006,Choi2006,Yang2013,Slenczka2022} Dopants are introduced sequentially by pickup, and the doped droplets are subsequently probed with laser-based techniques that interrogate the structure and the electronic or nuclear dynamics of the dopants.\cite{Callegari2001,Stienkemeier2001,Mudrich2014,Bruder2022} A basic question in all such experiments is where the dopant is located: Is it solvated in the interior of the droplet or does it reside at the surface? The answer depends on the balance between the dopant--helium interaction and the energy required to create a cavity in the liquid,\cite{Ancilotto1995JLTP} and it strongly influences the spectroscopy and dynamics of the dopant.

Most atoms and molecules are solvated inside helium droplets. Alkali atoms and small alkali clusters are the prominent exception: theory and experiment agree that they reside in dimples at the droplet surface,\cite{Ancilotto1995ZPB,Ancilotto1995PRB,Stienkemeier1995ZPB,Stienkemeier1996,Higgins1998,Stark2010} because the diffuse valence electron interacts repulsively with the surrounding helium. The alkaline-earth atoms span the range between surface location and solvation. Ca, Sr, and Ba are predicted\cite{Lovallo2003,Hernando2007} and observed\cite{Stienkemeier1997,Stienkemeier1999,Ren2007} to reside in deep surface dimples, although resonant two-photon ionization spectra of Sr indicate that both surface and interior sites may be populated.\cite{Lackner2018} Mg is a borderline case. Diffusion Monte Carlo and density-functional (DFT) calculations predict a transition from a surface dimple to a solvated state as the number of He atoms increases beyond a few tens,\cite{Mella2005,Hernando2008,Navarro2012} the precise threshold depending on the theoretical treatment,\cite{Mella2005,Navarro2012} and calculations for large droplets generally find Mg to be solvated.\cite{Hernando2007,Hernando2008,Krotscheck2016} Laser-induced fluorescence and resonant two-photon ionization experiments are consistent with solvation of Mg in large droplets,\cite{Reho2000} whereas the electron-energy dependence of the ionization yield has been interpreted as evidence for a location at or near the surface.\cite{Ren2007} When several Mg atoms are picked up, DFT calculations predict a metastable ``foam'' in which the atoms are kept apart by layers of helium,\cite{Hernando2008} and spectroscopic signatures of a metastable complex that collapses upon excitation have been reported.\cite{Stadlhofer2025,Przystawik2008,Gode2013,Kazak2019,Kazak2022} Other calculations\cite{Krotscheck2016} and recent beam-depletion measurements\cite{Tanyag2025} instead point to compact Mg clusters. Concerning the location of Mg$_\textrm{n}$ clusters on He droplets, path-integral Monte Carlo simulations predict solvation of small clusters ($n\leq30$),\cite{Hoeller2015} but experimental verification is still pending.

Diatomic molecules composed of an alkali and an alkaline-earth atom add a further dimension to these questions. Their $^2\Sigma^+$ ground state carries both an electric and a magnetic dipole moment, which has made them attractive targets for the production of ultracold polar molecules.\cite{Zuchowski2010,Barbe2018,Pototschnig2014} In helium droplets, LiCa, RbSr, and RbCa have been studied by resonance-enhanced multiphoton ionization and laser-induced fluorescence spectroscopy, aimed primarily at assigning electronic transitions by comparison with ab initio calculations.\cite{Krois2013,Lackner2014,Krois2014,Pototschnig2014,Pototschnig2015} The spectra of LiCa resemble those of surface-bound alkali dimers in triplet states, suggesting a surface location,\cite{Krois2013} and RbSr is also described as residing at the surface,\cite{Lackner2014,Krois2014} but direct structural information on such molecules on droplets is lacking. NaMg is a particularly interesting member of this family because it combines the heliophobic Na atom with the borderline Mg atom. With the exception of a chemiluminescence study testing the applicability for excimer lasers,\cite{Benard1982}  NaMg has so far only been studied theoretically.\cite{Bauschlicher1992,Augustovivcova2012,Li2018,Houalla2019,Gaddour2024} This raises the question of whether NaMg resides at the surface, like Na, or is solvated, like Mg.

Here we address this question with laser-induced Coulomb explosion imaging (CEI).\cite{Vager1989,Codling1993,Posthumus2004,Yatsuhashi2018,Schouder2022} An intense femtosecond laser pulse rapidly removes several electrons from the molecule, and the resulting multiply charged molecular ion fragments into cations that are accelerated apart by their mutual electrostatic repulsion. The final velocity vectors of the fragment ions reflect the structure of the molecule at the instant of ionization, so that, e.g., the distribution of internuclear distances in a diatomic molecule can be retrieved from the kinetic energy release.\cite{Stapelfeldt1995,Chelkowski1999,Ergler2006,Kunitski2021} CEI has been applied to molecules and molecular dimers inside He droplets\cite{Christiansen2016,Shepperson2017,Pickering2018,Schouder2021} and to alkali dimers and trimers on the droplet surface.\cite{Kristensen2022,Kristensen2023,Albrechtsen2024,Kranabetter2024,Jyde2024} The helium environment leaves characteristic imprints on the fragment ions. Ions created inside a droplet must traverse the liquid; they lose kinetic energy, are scattered, and often leave with He atoms attached.\cite{Braun2007,Christiansen2016,Shepperson2017,Albrechtsen2023} Ions from Coulomb explosion of surface-bound alkali dimers, in contrast, leave the droplet with kinetic energies close to those of isolated molecules,\cite{Kristensen2023,Albrechtsen2024} but their trajectories are bent by the attraction to the droplet, such that their relative emission angle deviates from 180$^\circ$ by an amount that grows with the droplet size.\cite{Kristensen2026}

In the present work, we use these signatures to determine the structure and location of NaMg formed in He droplets. Using covariance analysis of the Na$^+$, Mg$^+$ or Mg$^{2+} $ fragment ions, we identify two Coulomb explosion channels of NaMg and distinguish them from those of Na$_2$ and Mg$_n$ also formed in the droplets. We find that the NaMg fragment ions are emitted with kinetic energies close to those expected for Coulomb explosion of isolated molecules and with narrow angular correlations. Furthermore, the internuclear-distance distribution peaks at the gas-phase equilibrium distance, and the relative emission angle exhibits the droplet-size-dependent deviation from axial recoil characteristic of surface-bound molecules. Together, these results show that NaMg resides at the droplet surface.

\section{Experimental setup}\label{sec:setup}

The experimental setup has been described in detail previously;\cite{Kristensen2023,Albrechtsen2024} only the essentials are given here. A continuous beam of He droplets is formed by expanding high-purity He gas at a stagnation pressure of 25~bar through a 5-$\mu$m nozzle held at $T_\mathrm{nozzle}=14$~K. Under these conditions, the droplets contain on average about $6000$ He atoms,\cite{Toennies2004,Gomez2011} and their sizes follow a log-normal distribution with a mean radius of $\sim4.0$~nm.\cite{Lewerenz1993,Harms1998} After passing a skimmer, the droplets traverse two resistively heated pickup cells in series, the first containing Na vapor (oven temperature 210$^\circ$C) and the second Mg vapor (380$^\circ$C). The vapor pressures are adjusted to maximize the fraction of droplets that pick up one atom of each species. Measurements with the reverse pickup order, Mg before Na, gave results indistinguishable from those presented here. Because the pickup follows Poisson statistics, droplets doped with two or more Na atoms or with two or more Mg atoms are also formed. The captured atoms are cooled to the droplet temperature and, when a Na and a Mg atom meet, they bind to form NaMg in the vibrational ground state of the $\mathrm{X}\,^2\Sigma^+$ electronic state. The binding energy, $\sim940$~cm$^{-1}$,\cite{Li2018} is dissipated by evaporation of roughly 190 He atoms.\cite{Brink1990,Toennies2004}

In the target region, the doped droplet beam is crossed at 90$^\circ$ by a focused beam of 800 nm, 50 fs (full width at half maximum, FWHM) laser pulses with a peak intensity of $\sim2\times10^{14}$~W/cm$^2$, linearly polarized parallel to the detector plane. The laser pulses multiply ionize the dopants, and the resulting ions are projected by a velocity map imaging (VMI) spectrometer\cite{Eppink1997} onto a microchannel plate detector backed by a phosphor screen, which is read out by a TPX3Cam.\cite{Zhao2017,Nomerotski2019} For every laser shot, the camera records the position and the time of arrival of each ion hit. After clustering of the triggered pixels,\cite{Ester1996} centroiding, and correction for time walk,\cite{pitters_time_2019,Bromberger2022} the time of flight (ToF) of each ion identifies its mass-to-charge ratio, $m/q$, and its position gives the velocity component parallel to the detector. Because all ions are recorded shot by shot, ions of different species detected in the same laser shot can be correlated, which is the basis for the covariance and coincidence analyses described below. Kinetic energy distributions, $P(\Ekin)$, are obtained from the two-dimensional ion images by inverse Abel transformation using the polar onion-peeling algorithm.\cite{Roberts2009} The pixel-to-velocity calibration is determined from the Na$^+$ + Na$^+$ Coulomb explosion channel of Na$_2$($\mathrm{a}\,^3\Sigma_u^+$) recorded with droplets doped only with Na.\cite{Kristensen2023}

The measurements of the relative emission angle in Section~\ref{sec:deflection} were recorded in a separate run at $T_\mathrm{nozzle}=15$~K and 13.5~K, with the same stagnation pressure. For these data, the three-dimensional velocity vector of each ion was obtained by combining its position with its ToF,\cite{Bromberger2022} as described in ref.~\citenum{Kristensen2026}.

\section{Coulomb explosion of NaMg}\label{sec:principle}

\begin{figure}[tbp]
\centering
\includegraphics[width=0.92\columnwidth]{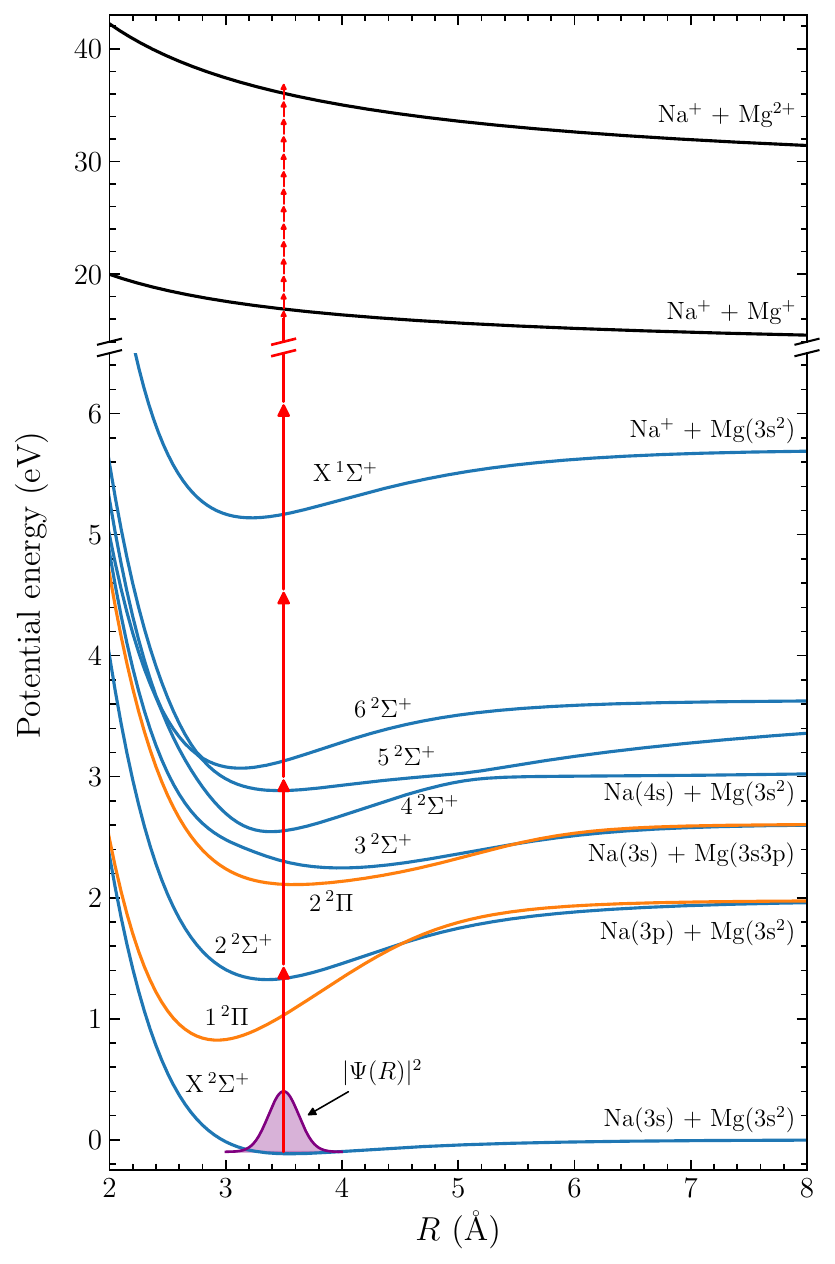}
\caption{Selected potential energy curves of NaMg. The neutral states (blue: $^2\Sigma^+$, orange: $^2\Pi$) are from ref.~\citenum{Li2018} and the $\mathrm{X}\,^1\Sigma^+$ ground state of NaMg$^+$ is from ref.~\citenum{Farjallah2020}, reproduced with permission. Black curves: the repulsive potential curves of NaMg$^{2+}$ (Na$^+$ + Mg$^+$) and NaMg$^{3+}$ (Na$^+$ + Mg$^{2+}$). The shaded curve shows the vibrational ground-state probability density, $|\Psi(R)|^2$, of the $\mathrm{X}\,^2\Sigma^+$ state, and the red arrows indicate the energy of 800-nm photons.}
\label{fig:pec}
\end{figure}

Figure~\ref{fig:pec} shows selected potential energy curves of NaMg. The ionization energies of Na and Mg are 5.14~eV and 7.65~eV, respectively, and removal of a second electron from Mg requires 15.04~eV, whereas removing a second electron from Na (47.3~eV) or a third from Mg (80.1~eV) requires far more energy.\cite{NIST_ASD} With the pulses used here, NaMg can therefore be doubly or triply ionized, leading to the two-body breakup channels
\begin{align*}
\mathrm{NaMg}^{2+} &\rightarrow \mathrm{Na}^+ + \mathrm{Mg}^+,\\
\mathrm{NaMg}^{3+} &\rightarrow \mathrm{Na}^+ + \mathrm{Mg}^{2+}.
\end{align*}
Since the Na$^+$ and Mg$^{2+}$ fragments are closed-shell ions with small polarizabilities, the NaMg$^{3+}$ potential is well approximated by the Coulomb potential, $V_{3+}(R) = 2e^2/(4\pi\varepsilon_0 R)$, where $R$ is the internuclear distance. In the NaMg$^{2+}$ channel, the Mg$^+$ ion retains its 3s electron, and we include its polarization by the field of the Na$^+$ ion:
\begin{equation}
V_{2+}(R) = \frac{e^2}{4\pi\varepsilon_0}\left(\frac{1}{R} - \frac{\alpha_{\mathrm{Mg}^+}}{2R^4}\right),
\label{eq:V2}
\end{equation}
where $\alpha_{\mathrm{Mg}^+}=35.0$~a.u.\ (5.19~Å$^3$) is the static dipole polarizability (volume) of Mg$^+$.\cite{Mitroy2010} If the ionization is fast compared to nuclear motion and no energy is lost to the environment, the potential energy at the internuclear distance $R$ is converted into kinetic energy, which momentum conservation divides between the recoiling fragments according to their masses, $m_\mathrm{Na}$ and $m_\mathrm{Mg}$:
\begin{equation}
\Ekin(\mathrm{Na}^+) = \frac{m_\mathrm{Mg}}{m_\mathrm{Na}+m_\mathrm{Mg}}V(R),
\label{eq:Ekin}
\end{equation}
and vice versa for $\Ekin(\mathrm{Mg}^{q+})$, with $q=1,2$. The values obtained at $R=3.55$~Å, the maximum of the probability density $|\Psi(R)|^2$ of the vibrational ground state obtained from the $\mathrm{X}\,^2\Sigma^+$ potential of ref.~\citenum{Li2018}, are listed in Table~\ref{tab:energies}.

\begin{table}[t]
\small
  \caption{\ Kinetic energies, $\Ekin$, and speeds, $v$, of the fragment ions for Coulomb explosion of isolated NaMg, Na$_2$, and Mg$_2$ molecules. The calculated values, $\Ekin^{\mathrm{calc}}$ and $v^{\mathrm{calc}}$, are obtained from eqn (\ref{eq:V2}) and (\ref{eq:Ekin}); for Mg$_2$, the polarization of both Mg$^+$ ions is included as in eqn (\ref{eq:V2}), whereas for Na$_2$ the Coulomb potential is used.\cite{Kristensen2022}}
  \label{tab:energies}
  \begin{tabular*}{0.48\textwidth}{@{\extracolsep{\fill}}llccc}
    \hline
    Channel & Ion & $\Ekin^{\mathrm{calc}}$ & $v^{\mathrm{calc}}$ & $\Ekin^{\mathrm{exp}}$\\
            &     & (eV) & (km/s) & (eV)\\
    \hline
    NaMg$^{2+}$         & Na$^+$    & 1.95 & 4.05 & 1.88\\
    & Mg$^+$    & 1.87 & 3.88 & 1.75\\
    NaMg$^{3+}$         & Na$^+$    & 4.14 & 5.90 & 3.80\\
    & Mg$^{2+}$ & 3.97 & 5.65 & 3.63\\
    Na$_2^{2+}$($\mathrm{a}\,^3\Sigma_u^+$)     & Na$^+$    & 1.39 & 3.42 & 1.33$^{a}$\\
    Na$_2^{2+}$($\mathrm{X}\,^1\Sigma_g^+$)     & Na$^+$    & 2.34 & 4.43 & 2.15$^{a}$\\
    Mg$_2^{2+}$         & Mg$^+$     & 1.69 & 3.68 & --\\
    \hline
  \end{tabular*}
  \footnotesize{$^{a}$~Measured for droplets doped with Na only, ref.~\citenum{Kristensen2022}.}
\end{table}

Our strategy for establishing whether NaMg is formed and, if so, where it is located, rests on three observables. (i) Correlations between Na$^+$ and Mg$^+$ (or Mg$^{2+}$) ions detected in the same laser shot: back-to-back emission with speeds obeying momentum conservation identifies a common NaMg parent, as opposed to two independently ionized atoms. (ii) The kinetic energies of the correlated ions: fragments from molecules in the droplet interior lose part of their kinetic energy on their way out of the droplet and may pick up He atoms,\cite{Braun2007,Christiansen2016,Shepperson2017} whereas fragments from surface-bound molecules are expected to leave with energies close to the gas-phase values in Table~\ref{tab:energies}, as found for alkali dimers.\cite{Kristensen2023,Albrechtsen2024} (iii) Deviations from axial recoil: the attraction of each ion to the droplet bends its trajectory, which, for a surface-bound diatomic molecule, results in a relative emission angle slightly smaller than 180$^\circ$\, with larger deviation for larger droplets.\cite{Kristensen2026}

\section{Results and discussion}

\subsection{Mass spectrum}\label{sec:mass_spec}

\begin{figure}[tbp]
\centering
\includegraphics[width=\columnwidth]{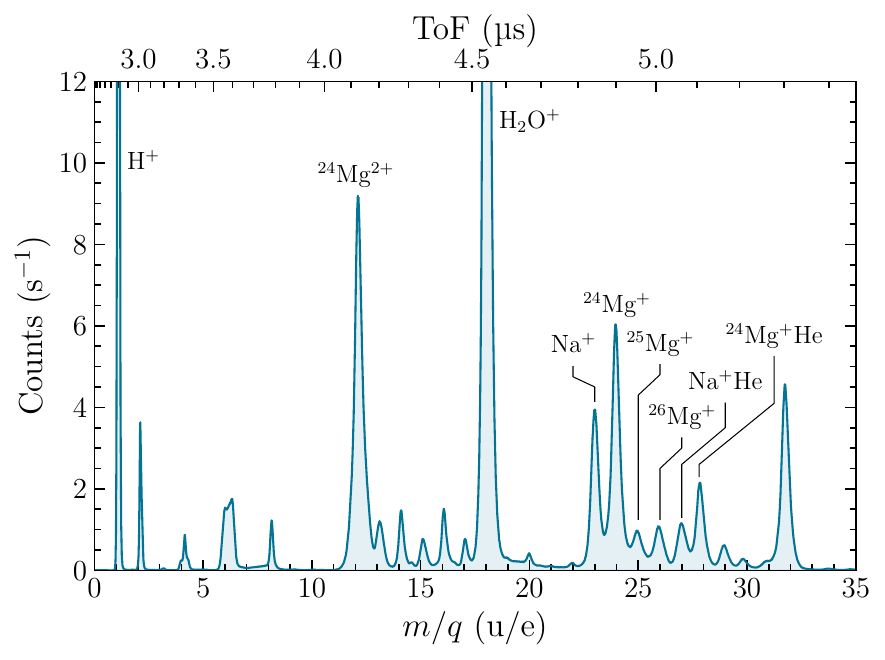}
\caption{Mass spectrum (with the corresponding ToF on the upper axis) recorded for He droplets that have passed both the Na and the Mg pickup cell. The peaks of interest are labeled. The H$^+$ and H$_2$O$^+$ ions stem from ionization of residual gas phase molecules in the target chamber.}
\label{fig:mass}
\end{figure}

Figure~\ref{fig:mass} shows a mass spectrum recorded with droplets that have passed both pickup cells. The ion species assigned to the major peaks are annotated. Besides H$^+$ and H$_2$O$^+$ ions originating from ionization of residual gas phase molecules in the target region, the spectrum contains a peak at $m/q=23$, assigned to Na$^+$ ions and peaks at $m/q=24$, 25, and 26, assigned to the three stable Mg isotopes. The three Mg peaks appear with intensities roughly consistent with the natural abundances (79:10:11), and in the following we consider only $^{24}$Mg, referring to $^{23}$Na$^{24}$Mg simply as NaMg. The strong peak at $m/q=12$ is assigned to $^{24}$Mg$^{2+}$, with a minor contribution from $^{12}$C$^+$ ions from ionization of residual gas molecules. Weak peaks at $m/q=27$ and 28 are assigned to Na$^+$He and Mg$^+$He, respectively. The presence of both Na- and Mg-containing ions, including Mg$^{2+}$, confirms that droplets pick up these atoms. The mass spectrum does, however, not reveal whether Na and Mg atoms have combined to form NaMg, nor if the ions are generated at the droplet surface or in its interior. For this, we turn to the velocity images of the ions and correlations between velocity and angular distributions.

\subsection{Velocity map images and kinetic energy distributions}\label{sec:vmi}

\begin{figure}[tbp]
\centering
\includegraphics[width=\columnwidth]{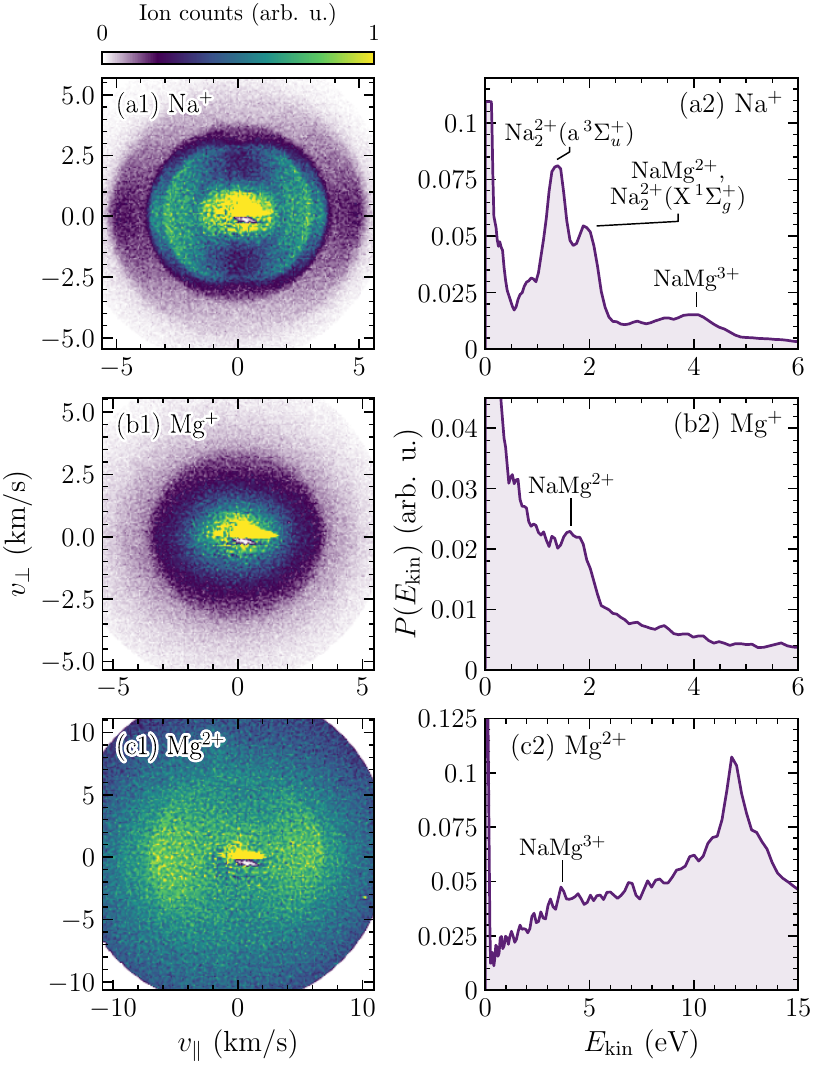}
\caption{(a1)--(c1) Two-dimensional velocity map images of Na$^+$, Mg$^+$, and Mg$^{2+}$ ions; $v_\parallel$ ($v_\perp$) is the velocity component parallel (perpendicular) to the droplet beam in the detector plane. Each image is individually normalized to its maximum (color bar). (a2)--(c2) The corresponding kinetic energy distributions obtained by inverse Abel transformation. The assignments of the main features are indicated; see text. The laser polarization is parallel to the $v_\parallel$ direction. }
\label{fig:vmi}
\end{figure}

The two-dimensional velocity images of Na$^+$, Mg$^+$, and Mg$^{2+}$ are displayed in Figs.~\ref{fig:vmi}(a1)--\ref{fig:vmi}(c1), together with the corresponding $P(\Ekin)$ in Figs.~\ref{fig:vmi}(a2)--\ref{fig:vmi}(c2). The intense signal at small velocities near the image centers is due to ionization of atoms effusing from the pickup cells and to dissociative ionization of dimers. Here, we do not consider this signal further. The image of the Na$^+$  ions is dominated by two rings that give rise to peaks at 1.39 and 1.88~eV in $P(\Ekin)$. The first is the well-known Na$^+$ + Na$^+$ Coulomb explosion channel of Na$_2$ in the lowest triplet state, $\mathrm{a}\,^3\Sigma_u^+$.\cite{Kristensen2022,Kristensen2023} The second peak is close to both the energy of 2.35~eV expected for the Na$^+$ + Na$^+$ Coulomb explosion channel of Na$_2$($\mathrm{X}\,^1\Sigma_g^+$)\cite{Kristensen2023} and the 1.95~eV expected for Na$^+$ ions from double ionization of NaMg and subsequent Coulomb explosion into a (Na$^+$, Mg$^+$) pair (Table~\ref{tab:energies}). Since the singlet channel is much weaker than the triplet channel for droplets doped with Na only,\cite{Kristensen2022,Kristensen2023} the relatively large amplitude of the second peak already hints at a contribution from NaMg. A broad feature centered near 4~eV, which is absent for droplets doped with Na only (not shown), matches the 4.14~eV expected for Na$^+$ ions from the NaMg$^{3+} \rightarrow \mathrm{Na}^+ + \mathrm{Mg}^{2+}$ Coulomb explosion channel.

The Mg$^+$ distribution, Fig.~\ref{fig:vmi}(b2), shows a shoulder around 1.73~eV, consistent with the 1.87~eV expected for Mg$^+$ ions from the NaMg$^{2+} \rightarrow \mathrm{Na}^+ + \mathrm{Mg}^+$ Coulomb explosion channel, on top of a broad background that increases toward low energies. The Mg$^{2+}$ image, Fig.~\ref{fig:vmi}(c1), is dominated by a broad distribution that fills the detector; this includes a uniform contribution from C$^+$ ions, which appear at the same mass-to-charge ratio as Mg$^{2+}$. A weak feature near 3.7~eV, close to the 3.97~eV expected for Mg$^{2+}$ ions from the NaMg$^{3+}$ channel, is seen on top of this background, whereas the dominant peak near 12~eV is truncated by the edge of the detector. The kinetic energy distributions thus contain features at the energies expected for Coulomb explosion of NaMg, but these overlap with contributions from other species. To establish their origin, we analyze the correlations between the ions.

\subsection{Covariance analysis}\label{sec:cov}

\begin{figure}[tbp]
\centering
\includegraphics[width=\columnwidth]{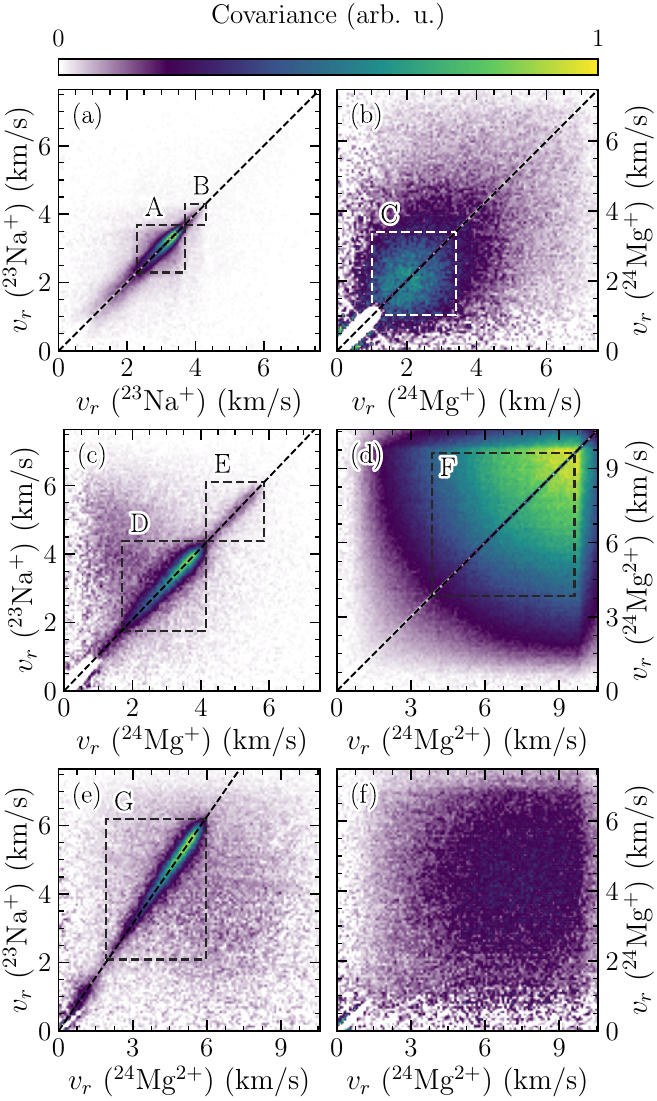}
\caption{Radial velocity covariance maps for the ion pairs (a) Na$^+$/Na$^+$, (b) Mg$^+$/Mg$^+$, (c) Mg$^+$/Na$^+$, (d) Mg$^{2+}$/Mg$^{2+}$, (e) Mg$^{2+}$/Na$^+$, and (f) Mg$^{2+}$/Mg$^+$. Each map is individually normalized. The dashed lines show the momentum-conservation condition $m_1 v_{r,1} = m_2 v_{r,2}$ for two-body breakup, and the dashed rectangles mark the islands A--G discussed in the text. For maps of identical ions, the trivial autocorrelation along the diagonal has been removed.}
\label{fig:radcov}
\end{figure}

\begin{figure*}[tbp]
\centering
\includegraphics[width=\textwidth]{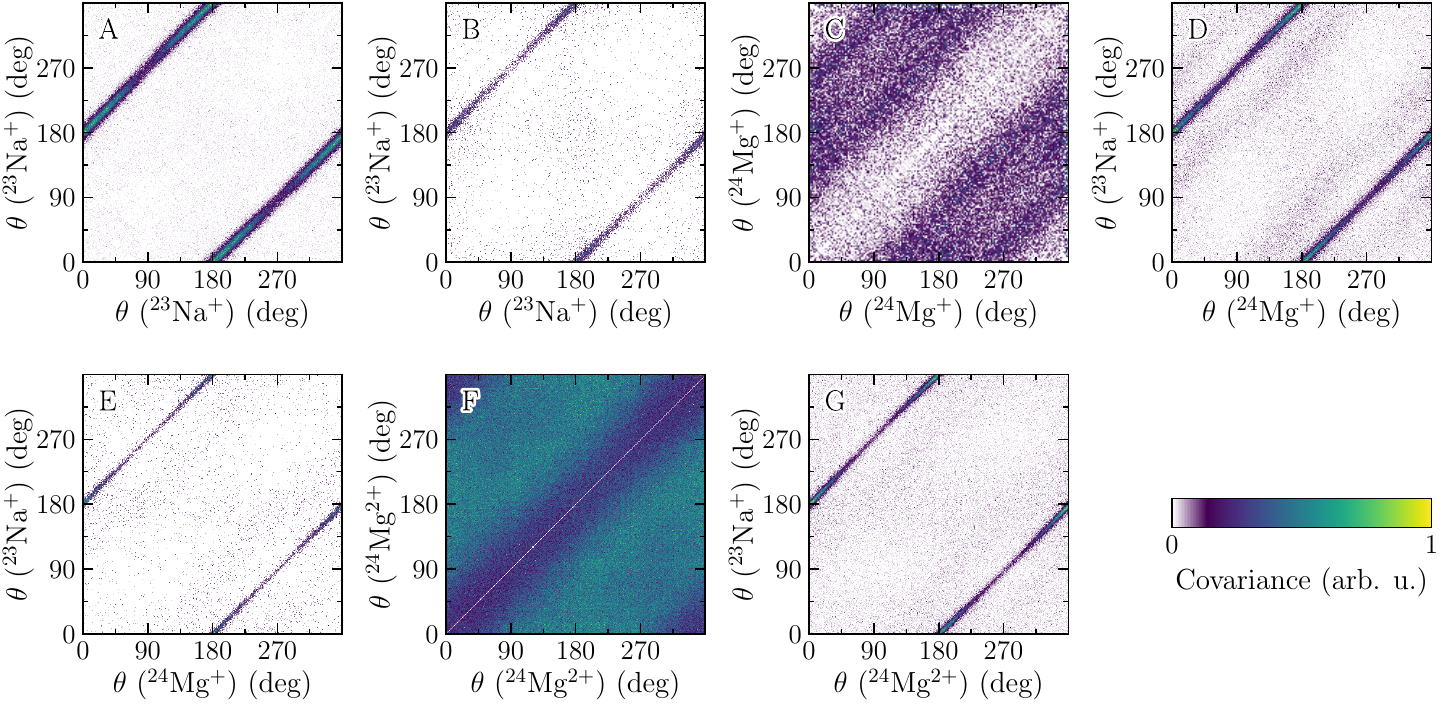}
\caption{Angular covariance maps for the ions within the islands A--G of the radial covariance maps in Fig.~\ref{fig:radcov}. Each map is labeled by the corresponding island and individually normalized. The angular bin size is 1$^\circ$, except for map C, where 2$^\circ$ was used because of the low ion speeds.}
\label{fig:angcov}
\end{figure*}

Ions that originate from the same molecule are necessarily detected in the same laser shot. We therefore compute the covariance\cite{Frasinski1989,Frasinski2016,Slater2014,Vallance2021}
\begin{equation}
\mathrm{cov}(X,Y) = \langle XY\rangle - \langle X\rangle\langle Y\rangle,
\label{eq:cov}
\end{equation}
where $X$ and $Y$ are the numbers of ions of two given species detected per laser shot within a given bin of radial velocity, $v_r$ (the speed in the detector plane), or of the emission angle, $\theta$, in the detector plane, and $\langle\cdot\rangle$ denotes the average over all laser shots. Evaluating eqn (\ref{eq:cov}) for all pairs of bins yields the covariance maps of the radial velocity distribution or of the distribution of emission angles, denoted radial velocity and angular covariance maps in the following. Because the ion velocities are projected onto the detector plane, ions from Coulomb explosion of a molecule rotated out of the detector plane gives a lower $v_r$. The features in the covariance maps, termed islands, therefore extend from the in-plane speeds toward lower values along the momentum-conservation line.

The radial velocity covariance maps for all six pair combinations of Na$^+$, Mg$^+$, and Mg$^{2+}$ are shown in Fig.~\ref{fig:radcov}. We first assign the islands, which are indicated by dashed rectangles, to Coulomb explosion channels. Figure~\ref{fig:radcov}(a), displaying the map between Na$^+$ and Na$^+$, has two distinct island A and B. In accordance with previous studies we assign those to Coulomb explosion of Na$_2$ in the $\mathrm{a}\,^3\Sigma_u^+$ and $\mathrm{X}\,^1\Sigma_g^+$ states, respectively.\cite{Kristensen2023} Figure~\ref{fig:radcov}(c) shows the map between Na$^+$ and Mg$^+$ and Fig.~\ref{fig:radcov}(e) the map between Na$^+$ and Mg$^{2+}$. In both panels, a pronounced island, labelled D and G, respectively, is present along the momentum-conservation line of a Na--Mg two-body breakup. Island D has its maximum at $(v_{r,\mathrm{Mg}^+},v_{r,\mathrm{Na}^+})\simeq(3.6,3.8)$~km/s, and island G at $(v_{r,\mathrm{Mg}^{2+}},v_{r,\mathrm{Na}^+})\simeq(5.3,5.5)$~km/s. These positions are close to, and because of the projection slightly below, the speeds expected for the NaMg$^{2+}$ and NaMg$^{3+}$ channels (Table~\ref{tab:energies}). 
The map between Mg$^+$ and Mg$^+$, Fig.~\ref{fig:radcov}(b), exhibits a single broad island C centered at $v_r\simeq2.2$~km/s, which does not extend beyond $\sim3.4$~km/s. For comparison, Coulomb explosion of an isolated Mg$_2$ molecule at its equilibrium distance of 3.89~Å\cite{Li2010Mg2} would give each Mg$^+$ ion 1.69~eV, i.e., 3.68~km/s. The map between Mg$^{2+}$ and Mg$^{2+}$, Fig.~\ref{fig:radcov}(d), shows a broad covariance (F) extending to the detector edge, and the map between Mg$^{2+}$ and Mg$^+$ , Fig.~\ref{fig:radcov}(f), shows no distinct structure. Finally, a weak island E appears at higher speeds in the map of the Mg$^+$ and Na$^+$ ions. Its origin is not established; it may stem from false coincidences caused by the partial overlap of the Na$^+$ and Mg$^+$ ToF peaks or it may originate from, e.g., a trimer containing both Na and Mg. It is not considered further here.

Next, Fig.~\ref{fig:angcov} shows the angular covariance maps of the ions within each of the islands A--G. Maps A, B, D, E, and G exhibit two narrow lines at $\theta_2=\theta_1\pm180^\circ$, i.e., the correlated ions are emitted back to back, as expected for a two-body breakup. Combined with the information from the radial covariance maps, this identifies islands A and B as originating from Coulomb explosion of Na$_2$ and islands D and G from Coulomb explosion of NaMg via the NaMg$^{2+}$ and NaMg$^{3+}$ channels, respectively. As such, the covariance analysis unambiguously shows that NaMg is formed in the droplets.

Map C is qualitatively different. It shows broad, poorly resolved lines at $\theta_2\simeq\theta_1\pm180^\circ$ as well as weaker structures near $\theta_2\simeq\theta_1\pm120^\circ$. The former is characteristic of Mg$_2$, and the latter of three-body breakup of triangular trimers,\cite{Kranabetter2024} indicating contributions from both Mg$_2$ and Mg$_3$. Map F shows no back-to-back correlation. Together with the high kinetic energies of the Mg$^{2+}$ ions involved (the Mg$^{2+}$ distribution recorded in coincidence with another Mg$^{2+}$ ion follows the 12-eV feature in Fig.~\ref{fig:vmi}(c2); see Fig.~\ref{fig:ke}(c)), this suggests that F stems from Coulomb explosion of larger Mg$_n$ clusters into several Mg$^{2+}$ ions.

\subsection{Location of Mg\texorpdfstring{$_n$}{n}, Na\texorpdfstring{$_2$}{2}, and NaMg inferred from the covariance maps}\label{sec:location_cov}

The covariance maps provide a first indication of the location of the different species. For gas-phase molecules, the fragment ions are unperturbed, which leads to well-defined islands in the radial velocity covariance maps and narrow lines in the angular covariance maps. For isolated I$_2$ molecules, for instance, widths of $\approx$1$^\circ$ were observed with a similar setup.\cite{Shepperson2017} For molecules inside droplets, the ions are scattered and decelerated by the helium on their way out of the droplet, so the islands are expected to broaden and shift toward lower speeds and the angular correlations to broaden substantially.\cite{Christiansen2016,Shepperson2017,Pickering2018,Schouder2021} For molecules at the surface, the ions are expected to be only weakly perturbed.\cite{Kristensen2023,Albrechtsen2024}

The Mg$_n$ signal shows the characteristics expected for an interior location. Island C in Fig.~\ref{fig:radcov}(b) is broad, the Mg$^+$ ions acquire typically well below half of the 1.69~eV expected for gas-phase Mg$_2$ at its equilibrium distance, and the angular correlations are broad and poorly resolved. The reduced energies may result from energy transfer to the helium as the ions move out of the droplet and possibly also from a larger Mg--Mg distance in the droplet.\cite{Hernando2008,Przystawik2008,Stadlhofer2025} Consistent with this, droplets doped with Mg only produce Mg$^+$He$_n$ ions with $n$ up to at least 40 (not shown), showing that Mg$^+$ ions are created inside the droplet. The interior location of Mg$_n$ is in line with theoretical predictions for the solvation of Mg\cite{Hernando2008,Krotscheck2016} and with the recent observation of compact Mg clusters.\cite{Tanyag2025}

The Na$_2$ and NaMg signals behave differently. Their islands are well defined and lie close to the gas-phase speeds, Fig.~\ref{fig:radcov}(a),(c),(e), and the angular correlations are narrow, Fig.~\ref{fig:angcov}. The FWHM of the distribution of the relative angle $\theta_2-\theta_1$ around 180$^\circ$ is 14$^\circ$ and 12$^\circ$ for A and B (Na$_2$), and 9$^\circ$ and 8$^\circ$ for D and G (NaMg). These widths include the finite resolution of the measurement, which, like the droplet-induced deflection discussed in Section~\ref{sec:deflection}, causes larger angular widths for slower ions. Indeed, the width scales approximately inversely with the ion speed. The important observation is that the angular correlations of the NaMg fragments are no broader than those of Na$_2$, a well-established surface species,\cite{Ancilotto1995PRB,Higgins1998,Kristensen2023} and far narrower than those of the solvated Mg$_n$. This points to a surface location of NaMg, which we examine further in the following sections.

\subsection{Coincidence-filtered kinetic energy distributions}\label{sec:coinc}

\begin{figure}[tbp]
\centering
\includegraphics[width=\columnwidth]{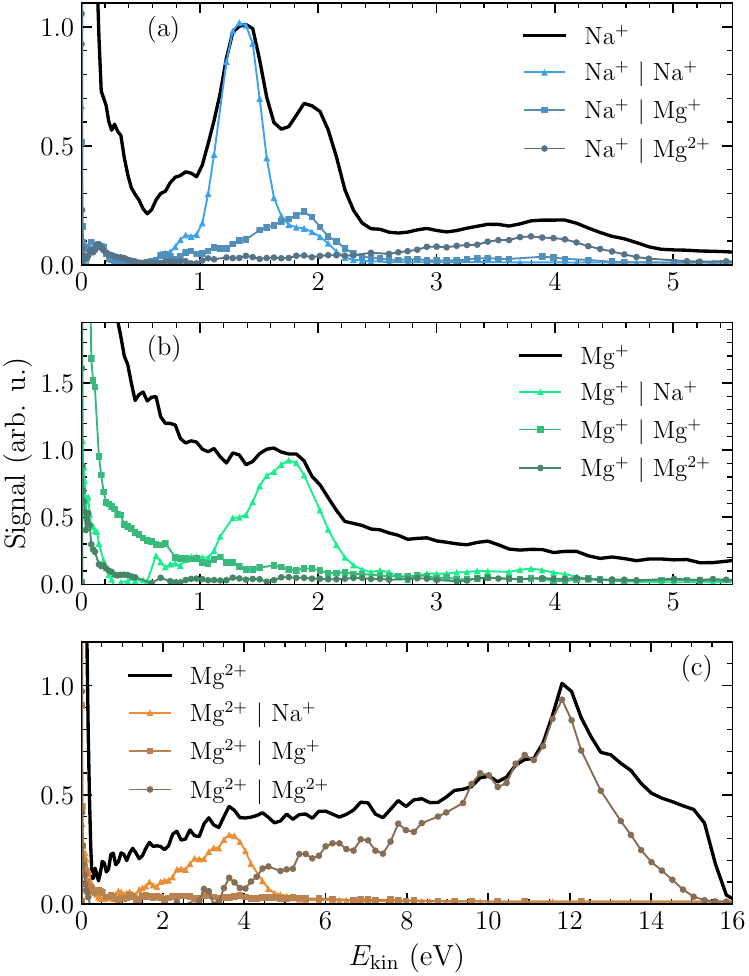}
\caption{Kinetic energy distributions of (a) Na$^+$, (b) Mg$^+$, and (c) Mg$^{2+}$. Black: all ions (unfiltered spectra from Fig.~\ref{fig:vmi}). Colored: ions detected in coincidence with a partner ion, labeled X\,$|$\,Y, where X is the ion whose distribution is shown and Y is the partner ion. The coincidence conditions are given in the text. All distributions in a panel are scaled by the same factor.}
\label{fig:ke}
\end{figure}

To isolate the kinetic energy distributions of the fragment ions from Coulomb explosion of NaMg, we apply a two-body coincidence filter.\cite{Albrechtsen2024} An ion is retained only if, in the same laser shot, a partner ion of the specified species is detected (i) in the opposite direction, $|\,|\theta_1-\theta_2|-180^\circ| < \theta_\mathrm{tol}$, and (ii) with matching momentum, $|m_1v_{r,1}-m_2v_{r,2}| < m_1 v_\mathrm{tol}$. We label the paired ions  X\,$|$\,Y, where X is the ion whose distribution is considered and Y is the partner ion. The tolerances are set by the widths of the corresponding angular and radial covariance features ($\theta_\mathrm{tol}=$ 10--12$^\circ$ for the NaMg channels and 17$^\circ$ for Na$_2$). The resulting distributions are shown in Fig.~\ref{fig:ke}.

The Na$^+$\,$|$\,Na$^+$ distribution in Fig.~\ref{fig:ke}(a) consists of a main peak at 1.33~eV from Coulomb explosion of Na$_2$($\mathrm{a}\,^3\Sigma_u^+$), showing that the filter efficiently rejects other contributions. The Na$^+$\,$|$\,Mg$^+$ and Mg$^+$\,$|$\,Na$^+$ distributions [Figs.~\ref{fig:ke}(a) and \ref{fig:ke}(b)] each display a single, well-defined peak at 1.88 and 1.75~eV, respectively (see Table~\ref{tab:energies}), free of the contributions from Coulomb explosion of Na$_2$ and Mg$_n$, that dominate the unfiltered spectra. The Na$^+$\,$|$\,Mg$^{2+}$ and Mg$^{2+}$\,$|$\,Na$^+$ distributions [Figs.~\ref{fig:ke}(a) and \ref{fig:ke}(c)] peak at 3.80 and 3.63~eV. The NaMg$^{3+}$ signal is weaker than the NaMg$^{2+}$ signal, as expected for the higher degree of ionization, but it is well separated from the broad Mg$^{2+}$ background. The ratio of the kinetic energy of Mg$^+$ (Mg$^{2+}$) to the kinetic energy of Na$^+$ is 0.93 (0.96) for the two channels, close to the ratio $m_\mathrm{Na}/m_\mathrm{Mg}=0.96$ dictated by momentum conservation [eqn (\ref{eq:Ekin})].

As summarized in Table~\ref{tab:energies}, the measured peak energies are 4--9\% below the values calculated for isolated NaMg at $R=3.55$~Å. A small downshift of the maximum of $P(\Ekin)$ is, however, expected even in the absence of any energy loss: for a broad distribution of internuclear distances peaked at some $R_0$, the Jacobian $|\text{d}R/\text{d}V|\propto R^2$ shifts the maximum of the kinetic energy distribution to energies below $V(R_0)$. This is confirmed by the analysis in Section~\ref{sec:wf}. We conclude that the fragment ions from Coulomb explosion of NaMg are emitted with the kinetic energies expected for an isolated molecule, in contrast to the strongly reduced energies of the Mg$^+$ ions from Coulomb explosion of Mg$_n$. Thus, the fragments from NaMg do not traverse any significant amount of helium, i.e., NaMg is not located in the droplet interior.

\subsection{Wave function imaging}\label{sec:wf}

\begin{figure}[tbp]
\centering
\includegraphics[width=\columnwidth]{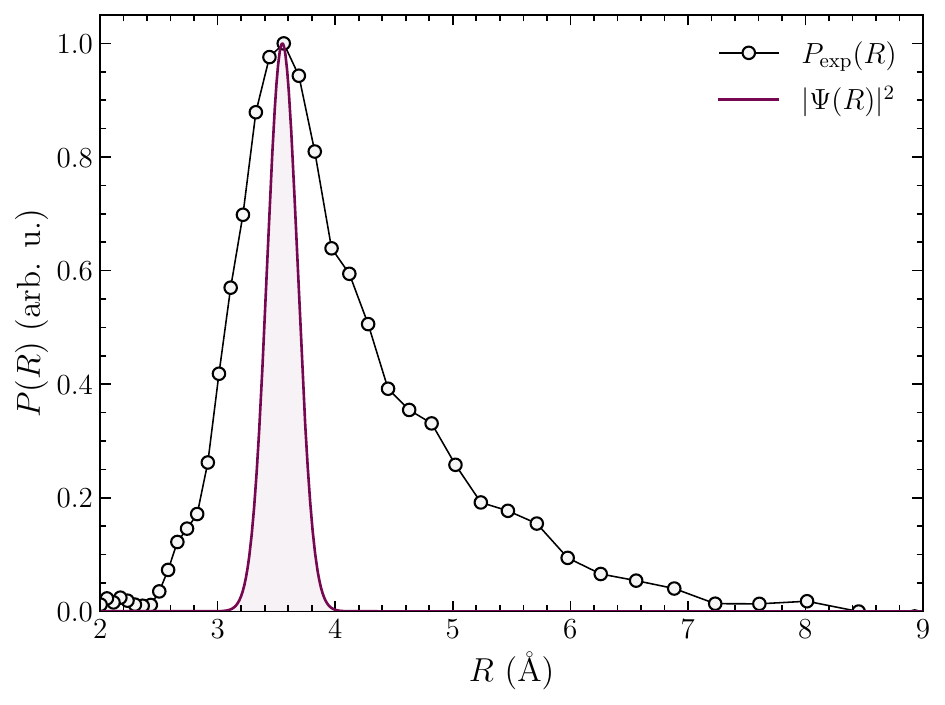}
\caption{Experimental internuclear-distance distribution, $\Pexp$ (open circles), obtained from the coincidence-filtered kinetic energies of the NaMg$^{3+}$ (Na$^+$ + Mg$^{2+}$) channel, compared with the calculated vibrational ground-state probability density, $|\Psi(R)|^2$, of the $\mathrm{X}\,^2\Sigma^+$ state of isolated NaMg (shaded curve). The peak heights of both distributions are normalized to unity.}
\label{fig:wf}
\end{figure}

Because the coincidence filter selects fragment ions of a particular species and ionization channel, the corresponding ion kinetic energy can be related to the internuclear distance at the instant of ionization. Thus,  the distribution of internuclear distances $P(R)$ can be obtained from the kinetic energy distribution $P(\Ekin)$.\cite{Stapelfeldt1995,Kristensen2023,Albrechtsen2024}
The total kinetic energy release is $E_\mathrm{tot}=E_{\mathrm{kin},1}(1+m_1/m_2)$, where index 1 (2) refers to the detected (partner) ion, and the distribution of internuclear distances is
\begin{equation}
P(R) = P(E_\mathrm{tot})\left|\frac{\text{d}V(R)}{\text{d}R}\right|,
\label{eq:PR}
\end{equation}
with $V(R)=V_{3+}(R)$ for the NaMg$^{3+}$ channel, which we use here because it is described by the pure Coulomb potential. The result, $\Pexp$, is compared in Fig.~\ref{fig:wf} with $|\Psi(R)|^2$ obtained by solving the stationary vibrational Schr\"odinger equation for the $\mathrm{X}\,^2\Sigma^+$ potential of ref.~\citenum{Li2018}.

The maximum of $\Pexp$ at 3.56~Å coincides with that of $|\Psi(R)|^2$ at 3.55~Å. Thus, within our accuracy, the most probable bond length of NaMg on the droplet is the same as that of the isolated molecule. However, $\Pexp$ is about four times broader than $|\Psi(R)|^2$ (FWHM of 1.22~Å\ versus 0.31~Å) and has a pronounced tail toward large $R$, which shifts its mean value to 4.1~Å\ compared with 3.54~Å\ for $|\Psi(R)|^2$. A similar broadening was observed for alkali dimers on He droplets.\cite{Kristensen2023,Albrechtsen2024,KristensenPhD2024} Several mechanisms may contribute. First, the finite resolution of the VMI spectrometer and the inverse Abel transformation broaden $P(\Ekin)$. Second, nuclear motion during the ionization process, for instance in transiently populated excited states of NaMg or NaMg$^+$, and the increase of the strong-field ionization probability with the internuclear distance\cite{Constant1996} favor large $R$. In a measurement with $\sim25$~fs pulses, the width of $\Pexp$ was only marginally reduced (not shown), suggesting that the pulse duration is not the main limitation. Third, a small and varying loss of kinetic energy, or a tilt of the molecular axis relative to the surface, which causes the fragment recoiling toward the droplet to be slowed down,\cite{Kristensen2023} would add a tail toward large $R$. For the present purpose, the main results are that $\Pexp$ peaks at the gas-phase equilibrium distance and that it shows no sign of the substantial energy loss expected for an interior location.

\subsection{Droplet-induced deflection of the fragment ions}\label{sec:deflection}

\begin{figure}[tbp]
\centering
\includegraphics[width=\columnwidth]{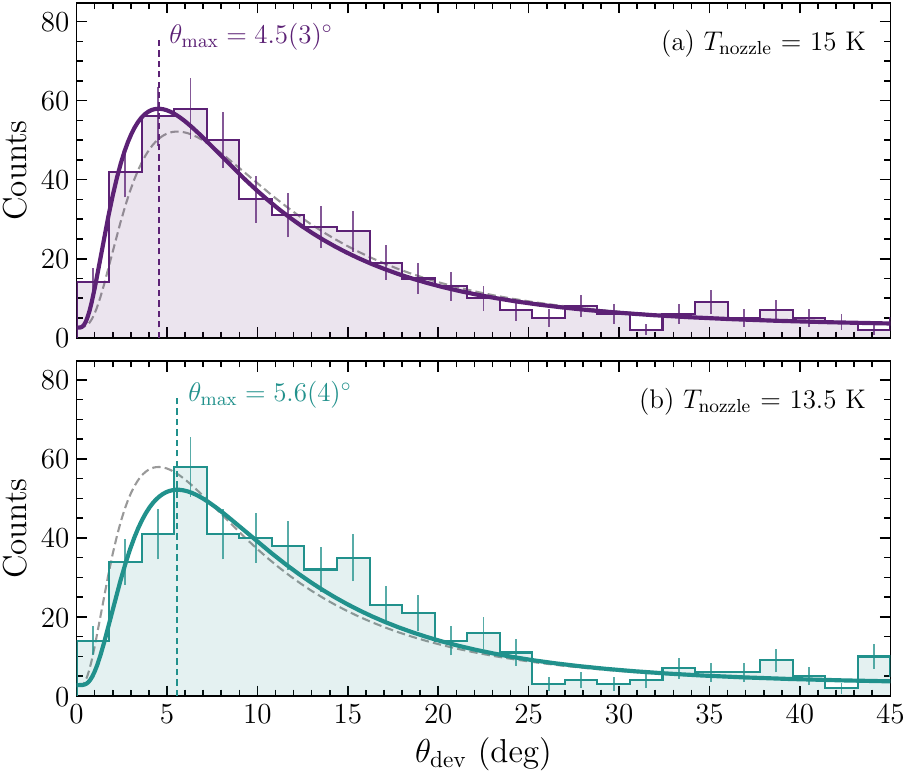}
\caption{Distribution of the deviation angle, $\thdev=180^\circ-\theta_\mathrm{rel}$, between the velocity vectors of coincident Na$^+$ and Mg$^{2+}$ ions from Coulomb explosion of NaMg, recorded at (a) $T_\mathrm{nozzle}=15$~K and (b) $T_\mathrm{nozzle}=13.5$~K. The error bars represent the statistical (counting) uncertainty. The solid curves are fits of a log-normal function plus a constant, and the vertical dashed lines mark the maxima of the fits, $\theta_\mathrm{max}$. For comparison, each panel also shows the fit of the other panel (gray dashed curve).}
\label{fig:deflection}
\end{figure}

The final test exploits the bending of the fragment ion trajectories by the droplet. For a surface-bound diatomic molecule, each fragment ion polarizes the nearby helium and is attracted toward the droplet while it moves away. As a result, the angle between the final 3D velocity vectors of the two ions, $\theta_\mathrm{rel}$, is smaller than 180$^\circ$. This was recently established for Rb$_2$ on He droplets, where the deviation angle, $\thdev=180^\circ-\theta_\mathrm{rel}$, follows a log-normal distribution whose maximum shifts to larger values as the mean droplet size increases, in good agreement with time-dependent DFT simulations.\cite{Kristensen2026,Ancilotto2017} The width of the distribution reflects the distribution of droplet sizes.\cite{Kristensen2026} In contrast, Coulomb explosion of a gas-phase molecule gives a $\thdev$ distribution peaked at zero with a width determined by the spectrometer response.\cite{Kristensen2026} For a molecule in the droplet interior, the fragments would be scattered and decelerated by the surrounding helium, causing a broad, featureless distribution of emission angles and substantially reduced kinetic energies, which are not observed for NaMg (Sections~\ref{sec:location_cov} and \ref{sec:coinc}).

Figure~\ref{fig:deflection} shows the measured $\thdev$ distributions for Na$^+$ + Mg$^{2+}$ ion pairs from NaMg recorded at nozzle temperatures of 15~K and 13.5~K, corresponding to mean droplet radii of approximately 32~Å\ and 41~Å.\cite{Toennies2004,Kristensen2026} Both distributions exhibit a pronounced maximum away from zero, on top of a weak, flat background. The maximum of the fitted curve is located at $\theta_\mathrm{max}=4.5^\circ\pm0.3^\circ$ for $T_\mathrm{nozzle}=15$~K and shifts to $5.6^\circ\pm0.4^\circ$ for the larger droplets produced at 13.5~K, while the distribution broadens toward larger angles. The shift is directly visible when each distribution is compared with the fit of the other (gray dashed curves). Both the nonzero most probable deviation and its increase with the droplet size are the signatures of the droplet-induced bending of the ion trajectories established for surface-bound Rb$_2$.\cite{Kristensen2026} Interestingly, the deviation angles are of the same magnitude as for Rb$^+$ ions from Coulomb explosion of Rb$_2$($\mathrm{a}\,^3\Sigma_u^+$) at comparable droplet sizes,\cite{Kristensen2026} even though the Mg$^{2+}$ and Na$^{+}$ fragments from Coulomb explosion of NaMg are 3--4 times faster. We ascribe this mainly to the double charge of the Mg$^{2+}$ ion: the polarization interaction with the helium scales with the square of the ion charge, so the Mg$^{2+}$ ion is attracted to the droplet much more strongly than a singly charged ion.\cite{Albrechtsen2023,Ancilotto2017} A quantitative comparison will require simulations analogous to those of ref.~\citenum{Kristensen2026}, which take the masses, charges, and speeds of the NaMg fragments as well as the orientation of the molecule relative to the surface into account. The observed deflection thus shows, independently of the kinetic energy analysis above, that NaMg resides at the droplet surface.

\subsection{Discussion}\label{sec:discussion}

The three different observables presented here, consistently show that NaMg is located at the droplet surface rather than in the interior: the kinetic energies of the correlated fragments are close to the gas-phase values, the internuclear-distance distribution peaks at the gas-phase equilibrium distance, and the relative emission angle deviates from axial recoil by an amount that depends on the droplet size. This is the case even though the Mg$_n$ clusters are solvated in He droplets. This result can be rationalized by the electronic structure of NaMg. Its $\mathrm{X}\,^2\Sigma^+$ ground state correlates with Na($3s$) + Mg($3s^2$), and the bond is weak ($\sim940$~cm$^{-1}$).\cite{Li2018,Gaddour2024} Therefore, NaMg retains a diffuse, Na-like valence electron, whose Pauli repulsion with the helium is the reason that alkali atoms and dimers reside at the surface.\cite{Ancilotto1995ZPB,Ancilotto1995JLTP,Stienkemeier2001} The heliophobic character of Na apparently outweighs the weak tendency of Mg to be solvated, so that the molecule as a whole behaves like the alkali dimers. Our results also imply that the two atoms combine efficiently regardless of the pickup order: a Mg atom captured after the Na atom reaches the surface-bound Na atom, and a Mg atom captured first does not remain isolated in the interior, as the reversed pickup order gave indistinguishable results (Section~\ref{sec:setup}). This contrasts with other dopant combinations, which have been found to remain spatially separated on the droplet.\cite{Lackner2018} Once formed, NaMg settles at the surface.

\section{Conclusions and outlook}

We have shown that the open-shell alkali--alkaline-earth molecule NaMg is formed by sequential pickup of a Na and a Mg atom by He nanodroplets, and we have used femtosecond laser-induced Coulomb explosion imaging to determine its structure and location. Radial and angular covariance maps of the fragment ions identify the Na$^+$ + Mg$^+$ and Na$^+$ + Mg$^{2+}$ breakup channels of NaMg and separate them from those of Na$_2$ and Mg$_n$ also formed in the droplets. The coincidence-filtered kinetic energies of the NaMg fragments agree to within 4--9\% with those expected for an isolated molecule, a deviation that is accounted for by the width of the internuclear-distance distribution. This distribution peaks at 3.56~Å, in agreement with the maximum of the calculated vibrational ground-state probability density of isolated NaMg at 3.55~Å, but it is about four times broader. Finally, the relative emission angle of the fragments deviates from 180$^\circ$ by several degrees. The deviation increases with the droplet size, which is the signature of ion trajectories bent by the attraction to the nearby droplet. These observations consistently show that NaMg resides at the droplet surface, like the alkali dimers.

The behavior of NaMg differs markedly from that of Mg$_n$ clusters also formed in the droplets. The Mg$^+$ fragments from Mg$_n$ have significantly less kinetic energy than that expected for gas-phase systems, they exhibit broad, poorly resolved angular correlations, and Mg$^+$He$_n$ fragment ions with $n$ up to 20-30 are observed. These observations are all characteristic of an interior location. For the family of alkali--alkaline-earth molecules, our results provide direct structural support for the surface location that has so far been inferred from the spectra of LiCa and RbSr on He droplets,\cite{Krois2013,Lackner2014,Krois2014} and they suggest that the surface location is a general property of these molecules, even when the alkaline-earth constituent on its own tends to be solvated.

The present work also illustrates more generally how covariance-based Coulomb explosion imaging can identify weakly bound heteronuclear complexes in a mixture of dopant species and, at the same time, determine their location relative to the droplet. The three observables used here are complementary. The kinetic energies of the correlated fragments and the internuclear-distance distribution reveal whether the fragments traverse the helium, whereas the droplet-induced deviation from axial recoil provides a direct signature of the proximity of the droplet, which does not rely on any spectroscopic information about the dopant. The approach should therefore apply to a broad range of surface-bound species, including those for which no spectroscopic data exist.

Several directions follow naturally. Laser-induced alignment experiments would reveal the orientation of NaMg relative to the droplet surface and its rotational dynamics in this anisotropic environment.\cite{Kranabetter2023,Kristensen2025} Time-dependent DFT simulations of the fragment trajectories,\cite{Ancilotto2017,Kristensen2026} which take the different masses, charges, and speeds of the NaMg fragments into account, would make it possible to extract the droplet size and the position of the molecule relative to the surface quantitatively from the measured deviation angles. Pump--probe measurements, as recently performed for alkali dimers,\cite{Jyde2024} could follow vibrational wave packets in NaMg and help clarify the origin of the broadening of the internuclear-distance distribution. Finally, it will be interesting to determine whether larger NaMg$_n$ complexes eventually submerge as Mg atoms are added, in analogy with the critical sizes for submersion of alkali clusters,\cite{Stark2010} and to extend the measurements to other alkali--alkaline-earth molecules such as LiCa and RbSr.\cite{Krois2013,Lackner2014}

\section*{Conflicts of interest}
There are no conflicts to declare.

\section*{Data availability}
The data that support the findings of this article are available from the authors upon reasonable request.

\section*{Acknowledgements}
H.S. acknowledges support from The Villum Foundation through a Villum Investigator Grant No.~25886. M.K. acknowledges support from the Austrian Science Fund (FWF) [10.55776/PAT1739725]. We thank Jan Th{\o}gersen for expert assistance with the laser system.



\balance


\bibliography{bibliography}
\bibliographystyle{rsc} 

\end{document}